\documentclass[]{pasj02} 
\usepackage[switch,mathlines]{lineno} % add line number to manuscript
\usepackage{multirow}
\usepackage{url}
\jyear{2026}
\Received{}%{yyyy/mm/dd}
\Accepted{}%{yyyy/mm/dd}
\begin{document} 
\nolinenumbers
\title{Neutral K-shell Lines from Galactic Center Molecular Gas Observed with XRISM/Resolve}

%Elemental Abundances and Supernova Enrichment of Galactic Center Molecular Clouds Probed by Neutral K-shell Lines with XRISM/Resolve
%Supernova Enrichment of Galactic Center Molecular Clouds Probed by Neutral K-shell Fluorescent Lines with XRISM/Resolve
%Neutral K-shell Fluorescent-Line Spectroscopy of Galactic Center Molecular Clouds with XRISM/Resolve: Elemental Abundance Ratios and Supernova Contribution
%Neutral K-shell Fluorescent Lines from Galactic Center Molecular Clouds Observed with XRISM/Resolve

%%% begin:list of authors
% Do NOT capitalize all letters in "textsc".
\author{
 Yuma \textsc{Aoki},\altaffilmark{1}\altemailmark\orcid{0009-0000-6477-7714} \email{yu.2876.2346@gmail.com} 
 Kumiko \textsc{Nobukawa},\altaffilmark{1}\orcid{0000-0002-0726-7862}
 Kentaro \textsc{Okada},\altaffilmark{1}\orcid{0009-0000-2757-8863}
 Masayoshi \textsc{Nobukawa},\altaffilmark{2}\orcid{0000-0003-1130-5363}
 Hideki \textsc{Uchiyama},\altaffilmark{3}\orcid{0000-0003-4580-4021}
 Shigeo \textsc{Yamauchi},\altaffilmark{4}
 Anje \textsc{Yoshimoto},\altaffilmark{4}
 Hironori \textsc{Matsumoto},\altaffilmark{5}
 Q. Daniel \textsc{Wang},\altaffilmark{6}\orcid{0000-0002-9279-4041}
 Yoshitomo \textsc{Maeda},\altaffilmark{7}\orcid{0000-0002-9099-5755}
 Yoshiaki \textsc{Kanemaru},\altaffilmark{7}\orcid{0000-0002-4541-1044}
 Kotaro \textsc{Fukushima},\altaffilmark{8}\orcid{0000-0001-8055-7113}
 and
 Mayura \textsc{Balakrishnan}\altaffilmark{9, 10}\orcid{0000-0001-9641-6550}
}

\altaffiltext{1}{Department of Science, Faculty of Science and Engineering, Kindai University, Osaka 577-8502, Japan}
\altaffiltext{2}{Faculty of Education, Nara University of Education, Takabatake-cho, Nara 630-8528, Japan}
\altaffiltext{3}{Faculty of Education, Shizuoka University, 836 Ohya, Suruga-ku, Shizuoka 422-8529, Japan}
\altaffiltext{4}{Faculty of Science, Nara Women's University, Kitauoyanishimachi, Nara, Nara 630-8506, Japan}
\altaffiltext{5}{Department of Earth and Space Science, Osaka University, Osaka 560-0043, Japan}
\altaffiltext{6}{Department of Astronomy, University of Massachusetts Amherst, 710 North Pleasant Street, Amherst, MA 01003, USA}
\altaffiltext{7}{Institute of Space and Astronautical Science (ISAS), Japan Aerospace Exploration Agency (JAXA), Kanagawa 252-5210, Japan}
\altaffiltext{8}{Department of Physics, Faculty of Science Division I, Tokyo University of Science, 1-3 Kagurazaka, Shinjuku-ku, Tokyo 162-8601, Japan}
\altaffiltext{9}{Department of Physics, McGill University, 3600 Rue University, Montr\'{e}al, Qu\'{e}bec, H3A 2T8, Canada}
\altaffiltext{10}{Trottier Space Institute at McGill, 3550 Rue University, Montr\'{e}al, Qu\'{e}bec, H3A 2A7, Canada}

%\footnotetext[$\dag$]{Present address: ....}
%%% end:list of authors

%% !!! Select 3 to 5 words from PASJ's key words !!! 
%% List of Key Words: https://academic.oup.com/pasj/pages/Pasj_Keywords 
%% "\KeyWords{ }" always has to be placed before ``\maketitle'' 

\maketitle
\begin{abstract}

We observed an X-ray-emitting molecular cloud at $(l,b)\sim(\timeform{0.1D},\, \timeform{-0.1D})$ in the Galactic center (GC) with the Resolve X-ray microcalorimeter onboard XRISM. The high-resolution spectrum reveals neutral K-shell emission lines from Ar, Ca, Cr, and Ni in addition to the prominent Fe fluorescence lines. These lines are interpreted as fluorescence from heavy elements in the molecular cloud following photoionization by external X-ray irradiation, most likely associated with past activity of the supermassive black hole Sagittarius A$^{\ast}$. Using the photoionization cross sections and fluorescence yields, we derived the abundances of Ar, Ca, Cr, and Ni relative to Fe from the measured line intensities. The Ca/Fe, Cr/Fe, and Ni/Fe abundance ratios are consistent with the corresponding solar ratios, whereas the Ar/Fe ratio is enhanced to $3\pm1$ times the solar ratio. While previous X-ray studies have measured the mean metallicity of molecular gas in the GC, this work provides the first direct measurement of its abundance pattern across the multiple individual heavy elements. We compared the measured abundance pattern with nucleosynthetic yields from core-collapse supernovae (CCSNe) and thermonuclear Type Ia supernovae (SNe Ia), and constrain the fraction of CCSNe among the supernovae responsible for the enrichment to be at least 40\%.

\end{abstract}

%\pagewiselinenumbers 
\section{Introduction}

The central $\sim$100 pc of the Galaxy is an active site of star formation \citep{Barnes2017}. The presence of young stellar populations and massive clusters revealed by near-infrared observations \citep{Paumard2006,Figer1999}, together with numerous supernova remnants identified at radio and X-ray wavelengths \citep{Koyama2018,Goldwurm2026}, provides clear evidence of this activity. Stars synthesize heavy elements in their interiors and return these newly produced elements to the interstellar medium (ISM) during the final stages of their evolution, including supernova (SN) explosions. Active star formation and the associated SN activity are therefore expected to drive chemical enrichment in the Galactic center (GC).

SNe are broadly classified into two major types: core-collapse supernovae (CCSNe) and Type Ia supernovae (SNe Ia). These two classes have different progenitor systems and nucleosynthetic pathways, and consequently produce characteristically different abundance patterns, particularly among intermediate-mass and Fe-peak elements. The present-day elemental composition of the GC ISM should therefore retain information on the relative contributions of CCSNe and SNe Ia to its chemical enrichment. Measurements of abundance ratios, especially those relative to Fe, can thus constrain their relative contributions and provide important clues to the star-formation and chemical-enrichment history of the GC.

Elemental abundances in GC stars have been investigated extensively through near-infrared spectroscopy, revealing a broad metallicity distribution that includes metal-rich populations \citep{Schultheis2019,Najarro2009}. Stellar abundances record the chemical composition of the gas from which the stars formed and therefore do not directly trace the present-day composition of the GC ISM. To probe the current chemical state of the GC, elemental abundances must instead be measured directly in the interstellar gas. The GC contains a large reservoir of molecular gas, known as the Central Molecular Zone (CMZ; e.g., \cite{Morris1996,Sofue2022}); however, the elemental composition of this cold molecular material remains poorly constrained.

X-ray fluorescence spectroscopy of molecular clouds in the GC provides a unique opportunity to measure their elemental composition. Irradiation by hard X-rays, most likely associated with past activity of Sgr A*, produces fluorescent K-shell emission lines from neutral or weakly ionized atoms in the molecular gas \citep{Koyama1996,Ponti2010,Clavel2013}. Suzaku observations detected prominent neutral Fe and Ni K-shell emission lines, as well as weaker fluorescent lines from Ar, Ca, Cr, and Mn \citep{Nobukawa2010}. Because Suzaku employed X-ray CCD detectors with an energy resolution of only $\sim$150--200 eV (FWHM) at 6 keV, accurate measurements of these weak lines were limited by spectral blending and contamination from neighboring emission features. With its high-resolution microcalorimeter Resolve, XRISM now enables these fluorescent lines to be spectrally resolved and measured with much higher precision \citep{Tashiro2025}. The relative line intensities of Ar, Ca, Cr, Mn, Fe, and Ni, when modeled with the relevant atomic processes and the illuminating X-ray spectrum, provide a direct probe of elemental abundance ratios of the cold ISM in the GC.

In this work, we use XRISM/Resolve observations of a GC molecular cloud to measure fluorescent K-shell emission lines from multiple neutral elements and determine their elemental abundance ratios. By comparing the observed abundance pattern with nucleosynthetic yields expected from CCSNe and SNe Ia, we constrain their relative contributions to the chemical enrichment  and investigate the star-formation and enrichment history in the central region of the Milky Way.

\section{Observations and Data Reduction}\label{sec:2}

Resolve \citep{Ishisaki2025, Kelley2025} consists of a $6\times6$ X-ray microcalorimeter array located at the focal plane of an X-ray Mirror Assembly (XMA; \cite{Hayashi2024}) and provides non-dispersive spectroscopy with an energy resolution of $\lesssim5~\mathrm{eV}$ over a field of view of  $\timeform{3.1'}\times\timeform{3.1'}$. The XMA has an angular resolution of approximately $\timeform{1.3'}$ in half-power diameter. Temporal variations of the Resolve energy scale are monitored using the onboard $^{55}$Fe calibration sources mounted on the filter wheel, which provide Mn~K$\alpha$ lines at  5.9~keV. The time-dependent gain variation was reconstructed using the effective-temperature method \citep{Porter2025,Eckart2025}.
We adopted systematic energy-scale uncertainties of 1~eV below 5.4~keV and 0.3~eV over 5.4--9.0~keV, following \citet{Eckart2025}. Observation-specific uncertainties in the time-dependent gain reconstruction were additionally evaluated using a calibration-pixel (pixel~12) measurements.

Xtend onboard XRISM consists of four X-ray CCD detectors located at the focal plane of an XMA similar to that used for Resolve \citep{Tamura2024}. It provides an energy resolution of 170--180~eV (FWHM) at 6~keV \citep{Uchida2025}. In this study, we used the Xtend data primarily for imaging, including confirmation of the locations and spatial extent of the observed regions.

\begin{figure}[!t]
  \begin{center}
  \includegraphics[width=\columnwidth]{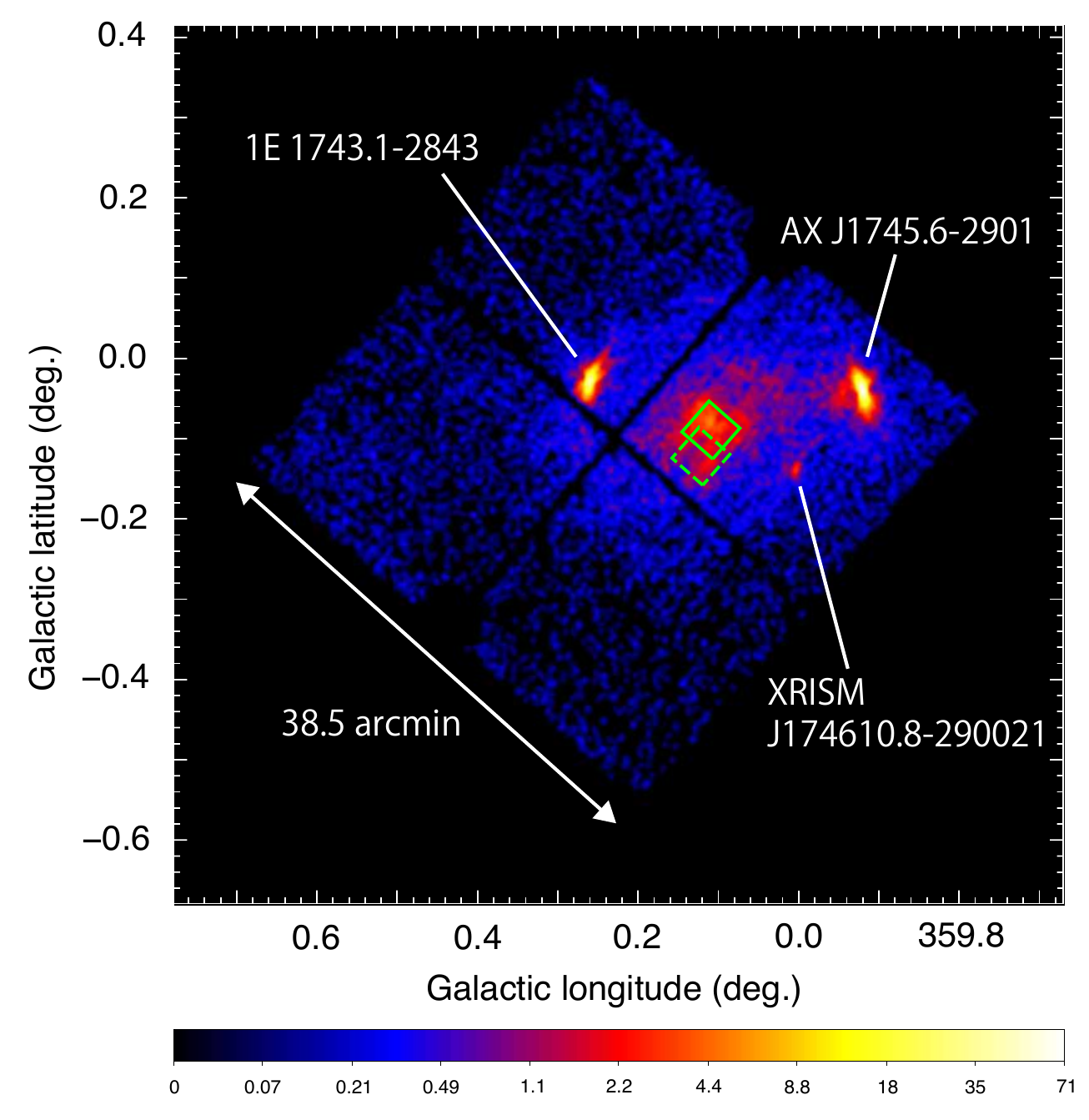}
  \end{center}
  \caption{
  XRISM/Xtend image of the GC region in the 6.3--6.5~keV band, corresponding to the neutral Fe K$\alpha$ emission, created from OBSID~300045010.
  The green squares indicate the Resolve fields of view: the solid square shows the observations with OBSIDs~300045010 and 300045020, while the dashed square shows the observation with OBSID~201052010.
  The positions of the labeled point sources 1E~1743.1$-$2843 \citep{DelSanto2006}, AX~J1745.6$-$2901 \citep{Tanaka2026}, and XRISM~J174610.8$-$290021 \citep{Yoshimoto2025} are also indicated.
  No vignetting correction or NXB subtraction was applied to this image.
  \\
  {Alt text: X-ray image of the GC region.}
  }
  \label{fig:xtend}
\end{figure}

We selected two adjacent fields covering one of the brightest X-ray-emitting molecular clouds at $(l,\, b)\sim (\timeform{0.1D},\, \timeform{-0.1D})$, which is the same target as \citet{Nobukawa2010}, in the GC for the XRISM observations (figure~\ref{fig:xtend}). 
The first field was observed twice, in February--March 2024 and August 2024. The second field was observed in March 2025. The Resolve observations were performed with the gate valve closed and the filter wheel in the open position, while Xtend was operated in the full-window mode. After the standard data processing performed by the XRISM team, the total effective exposure time of the three observations covering the two fields was $\sim260$~ks. A summary of the observations is given in table~\ref{tab:obslog}.

\begin{table*}
\tbl{Observation data log.}{%
\centering
\begin{tabular}{cccccccc}
\hline
\multirow{2}{*}{ObsID} &
\multirow{2}{*}{R.A.} &
\multirow{2}{*}{Dec.} &
\multirow{2}{*}{$l$} &
\multirow{2}{*}{$b$} &
\multicolumn{2}{c}{Observation Date} &
Exposure Time \\
 &  &  &  &  & Start (UT) & End (UT) & (ks) \\
\hline
300045010 &
$\timeform{266.5526D}$ &
$\timeform{-28.8905D}$ &
$\timeform{0.1062D}$ &
$\timeform{-0.0866D}$ &
2024-02-29 10:36:50 &
2024-03-02 08:01:10 &
$74.8$ \\
300045020 &
$\timeform{266.5621D}$ &
$\timeform{-28.8879D}$ &
$\timeform{0.1127D}$ &
$\timeform{-0.0923D}$ &
2024-08-23 13:03:59 &
2024-08-25 03:22:37 &
$64.3$ \\
201052010 &
$\timeform{266.5917D}$ &
$\timeform{-28.8968D}$ &
$\timeform{0.1186D}$ &
$\timeform{-0.1191D}$ &
2025-03-16 16:55:25 &
2025-03-19 16:47:39 &
$119.8$ \\
\hline
\end{tabular}}
\label{tab:obslog}
\end{table*}

Our analysis started from the cleaned Resolve and Xtend event files distributed as part of the standard XRISM data products. Subsequent data processing was performed with HEASoft version 6.36 using the XRISM calibration database (CALDB) version 20241115. Spectral fitting was carried out with XSPEC version 12.15.1. For the Resolve data, pixel~12, which does not observe celestial X-rays, was excluded from the science spectra. We applied additional event screening recommended in the XRISM Data Reduction Guide version 1.0 uniformly to all observations. In particular, only events classified as High-primary (Hp) were selected, and pixel~27 was excluded because it is known to exhibit anomalous gain behavior. 

Redistribution matrix files (RMFs) were generated using \texttt{rslmkrmf} with the \texttt{x-large} option. Following the XRISM Quick Start Guide version 3.2, we used the 3--10~keV event files to generate the RMFs.
%, with Low-secondary (Ls) events excluded. 
Ancillary response files (ARFs) were generated using \texttt{xaarfgen}. For the ARF calculations, we assumed a uniform circular source with a radius of $3'$ using the \texttt{flatcircle} spatial distribution, centered at the detector coordinates $(\mathrm{DETX},\, \mathrm{DETY})=(3.5,\, 3.5)$.

Before combining the spectra from the individual observations, we applied Doppler corrections to transform the photon energies to the Solar-system barycentric frame. For each observation, we calculated the line-of-sight component of the Earth's orbital velocity toward the  pointing direction using the algorithm of \citet{Stumpff1980} and applied the corresponding first-order Doppler correction to the event energies. The velocity corrections were $+28.8~\mathrm{km~s^{-1}}$, $-26.6~\mathrm{km~s^{-1}}$, and $+29.6~\mathrm{km~s^{-1}}$ for ObsIDs 300045010, 300045020, and 201052010, respectively. At 6.4~keV, these correspond to energy shifts of $+0.62~\mathrm{eV}$, $-0.57~\mathrm{eV}$, and $+0.63~\mathrm{eV}$, respectively. We then combined the spectra from the three observations and treated the resulting dataset as a single spectrum in the subsequent analysis. This procedure maximizes the photon statistics for measurements of the weak neutral emission lines.
The ARF and RMF for each observation were also combined using \texttt{marfrmf}. The resulting response files were then merged with \texttt{addrmf}, weighted by the effective exposure time of each observation.

We adopted the \textit{C}-statistic \citep{Cash1979} throughout the spectral fitting because some spectral bins contain only a small number of counts. 
Parameter uncertainties were evaluated using two methods. The uncertainties denoted by $\mathrm{Error}_{\Delta}$ are the 90\% confidence intervals for one interesting parameter calculated using the \texttt{error} command in XSPEC. Those denoted by $\mathrm{Error}_{\mathrm{M}}$ are the 90\% credible intervals derived from Markov chain Monte Carlo (MCMC) simulations. The MCMC simulations were performed using the Goodman--Weare algorithm implemented in XSPEC \citep{GoodmanWeare2010}, with 100 walkers. A total of 100000 samples were retained after discarding the first 50000 samples as burn-in. Unless otherwise stated, uncertainties quoted in the text based on $\mathrm{Error}_{\Delta}$. The error bars of the spectra shown in figures~\ref{fig:spectrum} and \ref{fig:line_zoom_spectra} represent $1\sigma$ statistical uncertainties.

The line of sight toward the GC is subject to strong interstellar absorption, which substantially attenuates X-rays below $\sim2~\mathrm{keV}$; we therefore restricted the spectral analysis to energies above 2~keV. Throughout the spectral analysis, we used AtomDB version 3.1.3 and adopted the solar abundance table of \citet{Lodders2009}, corresponding to \texttt{lpgs} in XSPEC. We also used the non-X-ray background (NXB) spectral model provided on the XRISM/HEASARC analysis page\footnote{\url{https://heasarc.gsfc.nasa.gov/docs/xrism/analysis/nxb/resolve_nxb_db.html}}. The NXB normalization was adjusted using the 20--25~keV band while the spectral fitting analysis was performed in the 2--10~keV band.

\section{Analysis and Results}
\label{sec:3}

\begin{figure*}[hbt]
  \begin{center}
  \includegraphics[width=1.0\textwidth]{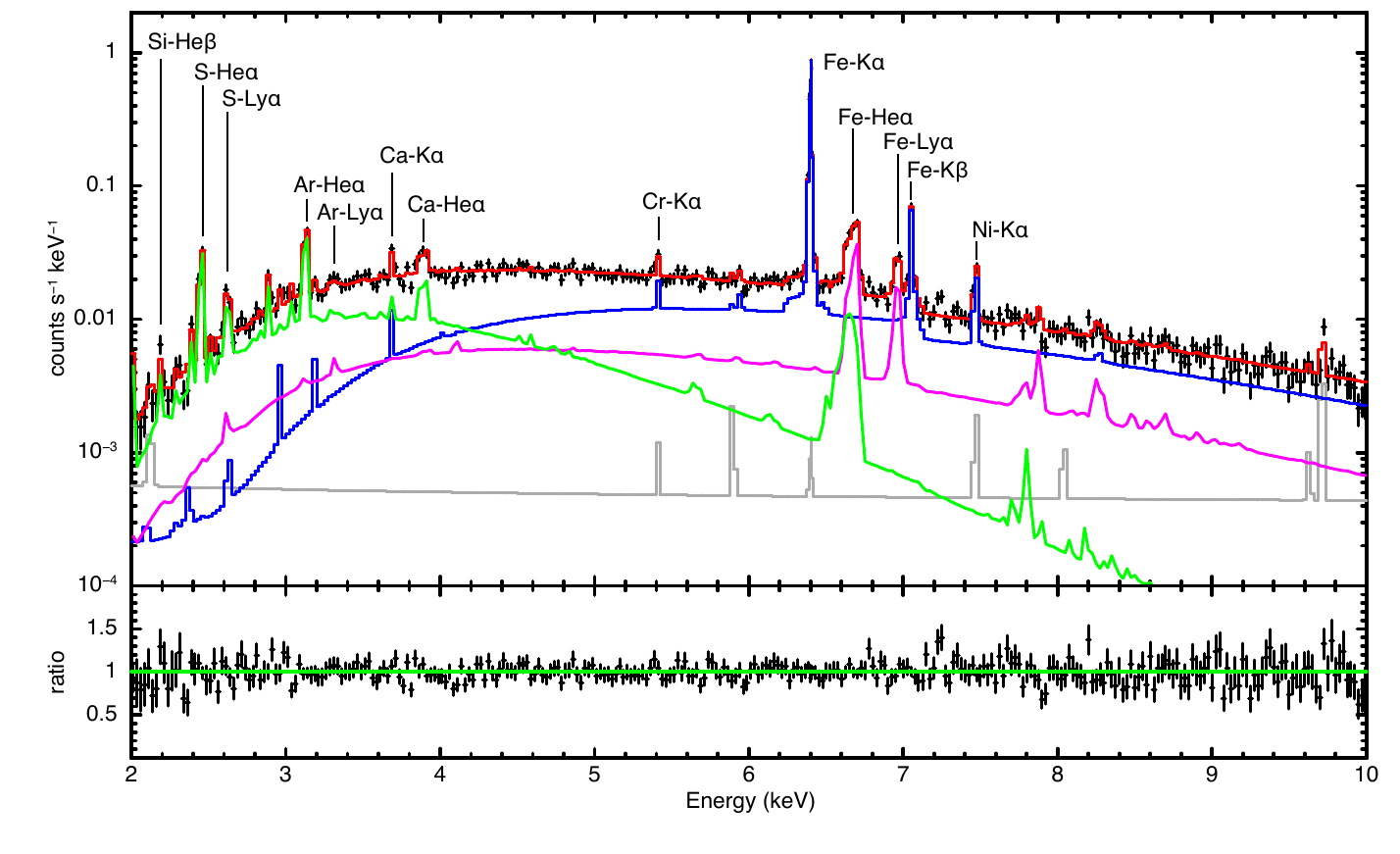}
  \end{center}
  \caption{
  Combined XRISM/Resolve spectrum of the GC region in the 2--10 keV band. The black points show the observed spectrum used in the spectral analysis. The red curve represents the best-fit model, which consists of the neutral reflection component from molecular gas, the low- and high-temperature plasma components, the cosmic X-ray background, and the non-X-ray background. The blue, magenta, and green curves show the neutral-line component, the high-temperature plasma component, and the low-temperature plasma component, respectively. The gray curve represents the non-X-ray background.
  \\
  {Alt text: Two panels share a common horizontal axis with an energy range of 2 to 10 kiloelectronvolts. The top panel shows the spectrum, and the vertical axis is on a logarithmic scale ranging from 0.0001 to 1 count per second per kiloelectronvolt. The bottom panel shows the ratio of the observed data to the model, and the vertical axis is on a linear scale ranging from 0.0 to 2.}
  }
  \label{fig:spectrum}
\end{figure*}

As demonstrated by previous X-ray observations (e.g., \cite{Nobukawa2010}), the GC spectrum contains emission lines from highly ionized ions produced by hot thermal plasmas, in addition to fluorescent lines from neutral or weakly ionized elements. Figure~\ref{fig:spectrum} shows the XRISM/Resolve spectrum. 
Prominent He-like and H-like K-shell emission lines of S, Ar, Ca, and Fe are clearly detected; the individual line identifications are indicated in the figure. 
In addition to the strong neutral Fe K$\alpha$ and K$\beta$ lines at 6.40 and 7.06~keV, respectively, neutral Ca K$\alpha$ and Cr K$\alpha$ lines are visible at  3.7 and 5.4~keV.

\subsection{Spectral Fitting with Neutral Fe K-shell Lines}
\label{subsec:fe_line_model}
To accurately measure these neutral fluorescent lines in the presence of thermal-plasma emission, we first adopted a spectral model for the GC emission based on the framework of \citet{Nobukawa2010}. Their model of the GC diffuse emission included low- and high-temperature CIE plasmas together with neutral emission from molecular gas. 
Our initial model consisted of the main emission and background components expected in the GC region: thermal plasma emission (Plasma), X-ray reflection from molecular gas (Neutral), the cosmic X-ray background (CXB), and the NXB. This model was designed to reproduce the broad-band continuum and the dominant Fe K-shell features and is expressed as
\begin{equation}
\begin{aligned}
    \mathrm{Model}
    ={}&
    \mathrm{Abs1}
    \times
    \left(
        \mathrm{Plasma}
        +
        \mathrm{Neutral}
    \right)
    \\
    &+
    \mathrm{Abs1}
    \times
    \mathrm{Abs1}
    \times
    \mathrm{CXB}
    \\
    &+
    \mathrm{NXB}.
\end{aligned}
\label{eq:fe_model}
\end{equation}
Here, Abs1 represents absorption by the ISM toward the GC and was modeled using \texttt{phabs} in XSPEC, with the hydrogen column density left as a free parameter. Because the CXB originates outside the Galaxy, it is absorbed by the full Galactic column along the line of sight. We approximated this column as twice that toward the GC emission components and therefore applied two Abs1 terms to the CXB. The CXB spectrum was modeled as a power law with the photo index of 1.4 and the normalization of $8.2\times 10^{-7} $~ph~s$^{-1}$~cm$^{-2}$~keV$^{-1}$~arcmin$^{-2}$ at 1~keV following \citet{Kushino2002}.

The thermal plasma emission was represented by two collisional ionization equilibrium (CIE) components. 
% \citet{Ryu2009} showed that the diffuse X-ray emission in the GC region can be described by thermal plasma components with characteristic temperatures of $\sim1$ and $\sim7$~keV. Similarly, 
We modeled the thermal emission with two \texttt{bvapec} components \citep{Smith2001},
\begin{equation}
    \mathrm{Plasma}
    =
    \mathrm{BVAPEC1}
    +
    \mathrm{BVAPEC2}.
    \label{eq:plasma_model}
\end{equation}
For each plasma component, the electron temperature, Doppler shift, Doppler broadening, and normalization were allowed to vary independently. We denote the first three parameters as $kT_{1}$, $v_{1}$, and $\sigma_{1}$ for the low-temperature component and $kT_{2}$, $v_{2}$, and $\sigma_{2}$ for the high-temperature component.
The elemental abundances were tied between the two plasma components.
%to reduce degeneracy in the broad-band modeling, following previous GC analyses \citep{Ryu2009,Nobukawa2010}. 
The abundances of elements with clearly detected thermal emission lines (Si, S, Ar, Ca, Fe, and Ni) were allowed to vary, while those of the remaining elements were fixed at solar values.

Following \citet{XRISM2027}, the neutral reflection component was modeled as an absorbed power-law continuum accompanied by neutral Fe emission lines (Lines$_{\mathrm{Fe}}$) and the Fe K$\alpha$ Compton shoulder (CS$_{\mathrm{Fe}}$). 
% A similar treatment of a cold reflection spectrum has also been applied to the XRISM/Resolve spectrum of the Circinus galaxy \citep{XRISMCircinus2026}. 
This component is expressed as
\begin{equation}
    \mathrm{Neutral}
    =
    \mathrm{Abs2}
    \times
    \left[
        A
        \left(
            E / 1~\mathrm{keV}
        \right)^{-\Gamma}
        +
        \mathrm{Lines}_{\mathrm{Fe}}
        +
        \mathrm{CS}_{\mathrm{Fe}}
    \right].
    \label{eq:neutral_fe_model}
\end{equation}
Here, Abs2 phenomenologically represents the net self-absorption associated with the molecular cloud. The absorption, the photon index $\Gamma$ and the normalization $A$ of the reflection continuum were free parameters. 
% The terms $\mathrm{Lines}_{\mathrm{Fe}}$ and $\mathrm{CS}_{\mathrm{Fe}}$ represent the neutral Fe emission lines and the CS associated with Fe K$\alpha$, respectively.

The neutral Fe emission lines were modeled using the laboratory profiles measured by \citet{Holzer1997}. In their phenomenological model, the Fe K$\alpha_1$, Fe K$\alpha_2$, and Fe K$\beta$ line complexes are each represented by a superposition of Lorentzian functions. To account for line broadening due to the velocity dispersion of the molecular cloud, we replaced the Lorentzian functions with Voigt functions. The centroid energy separations, natural widths, and relative intensities of the subcomponents within each line complex were fixed to the values of \citet{Holzer1997}. The total normalizations of Fe K$\alpha_{1,2}$ (K$\alpha_1$ + K$\alpha_2$) and Fe K$\beta$ were independent free parameters. The Doppler broadening of the Voigt functions, $\sigma_{\mathrm{Fe}}$, was tied across the complexes. We also applied a common Doppler shift, $v_{\mathrm{Fe}}$, to all complexes.
In addition, \citet{XRISM2027} reported an unidentified line at $\sim6425$~eV. We therefore added a Voigt function ($\mathrm{Line}_{6425\mathrm{eV}}$) to our model to represent this line, with its centroid energy, intensity, natural width, and Doppler broadening left as free parameters. These parameters have a negligible effect on the best-fit parameters of the main Fe K$\alpha$ and K$\beta$ line complexes.
The resulting line component is expressed as
\begin{equation}
    \mathrm{Lines}_{\mathrm{Fe}}
    =
    \mathrm{Fe~K}\alpha_{1}
    +
    \mathrm{Fe~K}\alpha_{2}
    +
    \mathrm{Fe~K}\beta
    +
    \mathrm{Line}_{6425\mathrm{eV}}.
    \label{eq:fe_lines_model}
\end{equation}

The CS$_{\mathrm {Fe}}$ component was modeled phenomenologically with multiple Gaussian components. The Gaussians were placed at fixed energies from 6.24 to 6.40~keV in steps of 10~eV, with their widths fixed at 10~eV. Their normalizations were linked, so that CS$_{\mathrm{Fe}}$ was described by a single free normalization parameter. The Doppler shift of the CS$_{\mathrm {Fe}}$ was tied to that of the Fe K line complexes.

Applying the model to the 2--10~keV spectrum yielded $C$-stat $=14952.7$ for 15973 degrees of freedom. 
Although the model reproduced the overall continuum and the dominant Fe K-shell features, residuals remained at the expected energies of fluorescent K-shell lines from other neutral elements. 
We therefore extended the model to include neutral lines from Ar, Ca, Cr, Mn, and Ni.

\begin{figure*}[!t]
  \begin{center}
  \includegraphics[
    width=1.0\textwidth,
    height=1.0\textheight,
    keepaspectratio
  ]{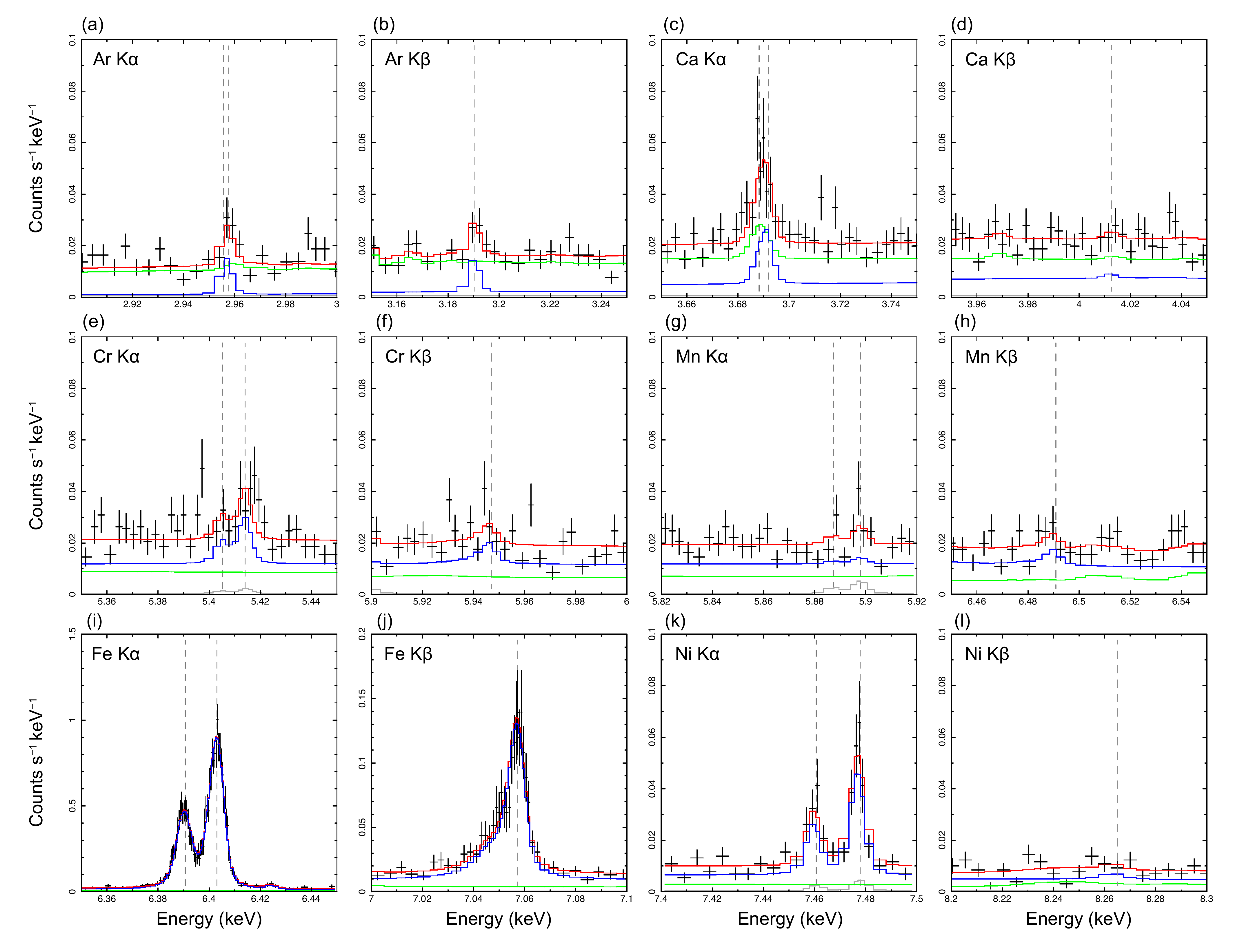}
  \end{center}
  \caption{
    Close-up spectra around the neutral K$\alpha$ and K$\beta$ lines of Ar, Ca, Cr, Mn, Fe, and Ni. The black points represent the observed data, and the red curve represents the best-fit model. The blue curve shows the molecular-gas component, including the neutral lines and the associated reflection continuum. The green and gray curves represent the thermal plasma emission and non-X-ray background, respectively. The vertical dashed lines indicate the rest-frame energies of the corresponding emission lines.
    \\
    {Alt text: Twelve panels are arranged in three rows and four columns. The horizontal axes show energy in kiloelectronvolts. The vertical axes show counts per second per kiloelectronvolt. All axes are on linear scales. The energy ranges and vertical axis ranges vary among the panels.}
  }
  \label{fig:line_zoom_spectra}
\end{figure*}

% \subsection{Neutral Fluorescent-Line Model}
\subsection{Extension to Neutral K-shell Lines of Ar, Ca, Cr, Mn, and Ni}
\label{subsec:laboratory_profile_model}

We extended the spectral model described in Section~\ref{subsec:fe_line_model} by adding the neutral K$\alpha$ and K$\beta$ lines of Ar, Ca, Cr, Mn, and Ni alongside the $\mathrm{Lines}_{\mathrm{Fe}}$ component.
The Ar line profiles were constructed using the centroid energies of \citet{Bearden1967}, natural widths of \citet{Krause1979} and \citet{Deslattes1964}, and the K$\alpha_{2}$/K$\alpha_{1}$ intensity ratio of \citet{Scofield1974}. The Ca line profiles were adopted from \citet{Ito2016} and \citet{Ito2018}, while those of Cr, Mn, and Ni were based on the results of \citet{Holzer1997}.
For each element, the centroid energy separations, natural widths, and relative intensities of the subcomponents within each line complex were fixed to the values reported in the respective references cited above. The total normalizations of the K$\alpha$ and K$\beta$ complexes were allowed to vary independently. All line components were modeled with Voigt profiles. Compton shoulders associated with elements other than Fe were neglected because their expected intensities are much weaker than that of the Fe K$\alpha$ Compton shoulder.
The Doppler shifts and broadenings of the Ar, Ca, Cr, and Mn lines were tied to those of the neutral Fe lines. For Ni, these parameters were tied between the K$\alpha$ and K$\beta$ lines but allowed to vary independently of those of Fe, in order to examine a possible velocity difference between Fe and Ni.

Fitting the 2--10~keV spectrum with the extended model yielded $C$-stat $=14745.1$ for 15961 degrees of freedom, corresponding to an improvement of $\Delta C=207.6$ for 12 additional free parameters relative to the model containing only the neutral Fe lines. The best-fit model is shown in figure~\ref{fig:spectrum}, and close-up spectra around the individual neutral K-shell lines are shown in figure~\ref{fig:line_zoom_spectra}. The best-fit plasma parameters are summarized in table~\ref{tab:bestfit_ref}, and the best-fit parameters of the Neutral component in table~\ref{tab:neutral_lines}.

The detection significances of  Ar, Ca, Cr, and Ni K$\alpha$ were 2.9$\sigma$, 3.5$\sigma$, 3.9$\sigma$, and 8.5$\sigma$, respectively. Only upper limits were obtained for Mn K$\alpha$ and several of the weaker K$\beta$ complexes. The absorption column density associated with the molecular gas was $N_{\rm H}({\rm Abs2})=(17.3\pm0.6)\times10^{22}~{\rm cm^{-2}}$, and the photon index of the reflection continuum was $\Gamma=2.14\pm0.01$.
The neutral Fe lines yielded a Doppler velocity of $v_{\rm Fe}=27\pm6~{\rm km~s^{-1}}$ and a velocity broadening of $\sigma_{\rm Fe}=52\pm14~{\rm km~s^{-1}}$. For the Ni lines, we obtained $v_{\rm Ni}=51\pm27~{\rm km~s^{-1}}$, consistent with the Fe velocity within the uncertainties. The Ni velocity broadening was constrained to $\sigma_{\rm Ni}<52~{\rm km~s^{-1}}$.
% The implications of these velocities are discussed in Section~\ref{subsec:gas_structure}.

\begin{table}
\tbl{Best-fitting spectral parameters for the plasma model.}{%
\begin{tabular}{lcccc}
\hline
Parameter & Unit & Value & $\mathrm{Error}_{\Delta}$ & $\mathrm{Error}_{\mathrm{M}}$ \\
\hline
Abs1 ($N_{\mathrm{H}}$) & $10^{22}\ \mathrm{cm^{-2}}$ & $7.4$ & $\pm0.2$ & $\pm0.2$ \\
$kT_{1}$     & keV         & $1.13$    & $\pm0.01$  & $\pm0.01$ \\
$kT_{2}$     & keV         & $7.0$     & $\pm0.4$   & $\pm0.4$ \\
$v_{1}$      & km s$^{-1}$ & $-363$    & $\pm27$    & $\pm26$ \\
$v_{2}$      & km s$^{-1}$ & $156$     & $\pm87$    & $\pm86$ \\
$\sigma_{1}$ & km s$^{-1}$ & $232$     & $\pm30$    & $\pm29$ \\
$\sigma_{2}$ & km s$^{-1}$ & $569$     & $\pm90$    & $\pm91$ \\
$Z$(Si)      & solar       & $1.0$     & $\pm0.2$   & $\pm0.2$ \\
$Z$(S)       & solar       & $1.2$     & $\pm0.1$   & $\pm0.1$ \\
$Z$(Ar)      & solar       & $1.5$     & $\pm0.2$   & $\pm0.2$ \\
$Z$(Ca)      & solar       & $0.9$     & $\pm0.2$   & $\pm0.2$ \\
$Z$(Fe)      & solar       & $1.04$    & $\pm0.07$  & $\pm0.07$ \\
$Z$(Ni)      & solar       & $\cdots$  & $<1.7$     & $<1.7$ \\
$\mathrm{EM}_{2}/\mathrm{EM}_{1}$ &  & $0.080$ & $\pm0.004$ & $\pm0.004$ \\
\hline
\end{tabular}}
\label{tab:bestfit_ref}

\begin{tabnote}
The subscripts 1 and 2 denote the low- and high-temperature plasma components, respectively.
The emission measure (EM) is defined as $\mathrm{EM}=\int n_e n_{\mathrm{H}}dV$ and has units of $\mathrm{cm^{-3}}$.
In XSPEC, the \texttt{bvapec} normalization is defined as
$K=10^{-14}\mathrm{EM}/(4\pi D_A^2)$, where $D_A$ is the angular diameter distance.
Since both plasma components are at the same distance, $\mathrm{EM}_{2}/\mathrm{EM}_{1}$ is equal to the ratio of their \texttt{bvapec} normalizations.
The upper limits on $Z$(Ni) are quoted at the 90\% level.
\end{tabnote}
\end{table}

\begin{table}
\tbl{Best-fitting surface brightnesses of the neutral lines and Compton shoulder, and other parameters associated with X-ray reflection from molecular gas.
\label{tab:neutral_lines}}{%
\small
\setlength{\tabcolsep}{3pt}
\begin{tabular}{lcccc}
\hline
\multicolumn{5}{c}{Surface brightnesses} \\ \hline
Component
  & SB\footnotemark[$\ast$]
  & $\mathrm{Error}_{\Delta}$
  & $\mathrm{Error}_{\mathrm{M}}$
  & Significance\footnotemark[$\dagger$] \\
  & & & & ($\sigma$) \\
\hline
Ar K$\alpha$       & $5.0$    & $\pm2.8$   & $\pm2.9$   & $2.9$ \\
Ar K$\beta$        & $1.7$    & $\pm1.1$   & $\pm1.1$   & $2.6$ \\
Ca K$\alpha$       & $1.1$    & $\pm0.5$   & $\pm0.5$   & $3.5$ \\
Ca K$\beta$        & $\cdots$ & $<0.25$    & $<0.29$    & $\cdots$ \\
Cr K$\alpha$       & $0.25$   & $\pm0.11$  & $\pm0.11$  & $3.9$ \\
Cr K$\beta$        & $0.12$   & $\pm0.09$  & $\pm0.09$  & $2.2$ \\
Mn K$\alpha$       & $\cdots$ & $<0.11$    & $<0.12$    & $\cdots$ \\
Mn K$\beta$        & $\cdots$ & $<0.14$    & $<0.15$    & $\cdots$ \\
Fe K$\alpha_{1,2}$ & $10.65$  & $\pm0.34$  & $\pm0.33$  & $52$ \\
%$\mathrm{Line}_{6425\mathrm{eV}}$ & $0.094$  & $\pm0.053$ & $\pm0.053$ & $2.9$ \\
CS$_{\mathrm{Fe}}$ & $0.49$   & $\pm0.21$  & $\pm0.21$  & $3.9$ \\
Fe K$\beta$        & $1.45$   & $\pm0.14$  & $\pm0.13$  & $17$ \\
Ni K$\alpha$       & $0.57$   & $\pm0.11$  & $\pm0.11$  & $8.5$ \\
Ni K$\beta$        & $\cdots$ & $<0.11$    & $<0.11$    & $\cdots$ \\
\hline
\multicolumn{5}{c}{Other parameters} \\ \hline
Parameter & Unit & Value
  & $\mathrm{Error}_{\Delta}$
  & $\mathrm{Error}_{\mathrm{M}}$ \\
\hline
$N_{\mathrm{H}}$ (Abs2)
  & $10^{22}~\mathrm{cm^{-2}}$ & $17.3$   & $\pm0.6$  & $\pm0.6$ \\
Photon index $\Gamma$
  & $\cdots$                  & $2.14$   & $\pm0.01$ & $\pm0.01$ \\
$v_{\mathrm{Fe}}$
  & $\mathrm{km\ s^{-1}}$     & $27$     & $\pm6$    & $\pm6$ \\
$v_{\mathrm{Ni}}$
  & $\mathrm{km\ s^{-1}}$     & $51$     & $\pm27$   & $\pm27$ \\
$\sigma_{\mathrm{Fe}}$
  & $\mathrm{km\ s^{-1}}$     & $52$     & $\pm14$   & $\pm14$ \\
$\sigma_{\mathrm{Ni}}$
  & $\mathrm{km\ s^{-1}}$     & $\cdots$ & $<52$     & $<60$ \\
\hline
\end{tabular}
}
\begin{tabnote}
\footnotemark[$\ast$]
Surface brightnesses given in units of
$10^{-6}$~photons cm$^{-2}$ s$^{-1}$ arcmin$^{-2}$.
%They were converted from the best-fit line fluxes using the solid angle of the uniform circular source region assumed in the ARF calculation.
For lines for which only upper limits were obtained, no best-fit surface
brightness is quoted, but upper limits are quoted at the 90\% confidence
level. \\
\footnotemark[$\dagger$]
The values are nominal detection significances estimated from
$\mathrm{Error}_{\Delta}$. 
%No detection significance is quoted for lines
for which only an upper limit was obtained.
\end{tabnote}
\end{table}

\subsection{Elemental Abundance Ratios of the Molecular Gas}
\label{subsec:abundance_ratio}

We next derived the elemental abundance ratios of the molecular gas from the measured fluorescent K$\alpha$ line intensities. Under the optically thin approximation, the intrinsic K$\alpha$ flux from element X can be expressed as
\begin{equation}
F_{\mathrm{X}}
=
C\,
A_{\mathrm{X}}\,
\eta_{\mathrm{X},\odot}\,
\omega_{\mathrm{X}}
\int_{E_{1,\mathrm{X}}}^{E_2}
\sigma_{\mathrm{X}}(E) E^{-\Gamma}\,dE ,
\label{eq:fluorescent_flux}
\end{equation}
where $A_{\mathrm{X}}$ is the abundance of element X in solar units, $\eta_{\mathrm{X},\odot}$ is its solar number abundance relative to hydrogen, $\omega_{\mathrm{X}}$ is the K$\alpha$ fluorescence yield, and $\sigma_{\mathrm{X}}(E)$ is the photoionization cross section used in the fluorescence calculation. The lower integration limit $E_{1,\mathrm{X}}$ is the K-shell ionization threshold, and the upper limit was fixed at $E_2=20~\mathrm{keV}$ in this calculation. 
The constant $C$ contains factors common to all elements, including the amount and geometry of the reflecting gas and the normalization of the illuminating continuum. We adopted the best-fit photon index, $\Gamma=2.14$, determined from the reflection continuum.

By taking the ratio to Fe, the common factor $C$ cancels, and the abundance ratio is given by
\begin{equation}
\frac{A_{\mathrm{X}}}{A_{\mathrm{Fe}}}
=
\frac{F_{\mathrm{X}}}{F_{\mathrm{Fe}}}
\frac{
\omega_{\mathrm{Fe}}\eta_{\mathrm{Fe},\odot}
}{
\omega_{\mathrm{X}}\eta_{\mathrm{X},\odot}
}
\frac{\displaystyle\int_{E_{1,\mathrm{Fe}}}^{E_2}
\sigma_{\mathrm{Fe}}(E)E^{-\Gamma}dE
}{\displaystyle\int_{E_{1,\mathrm{X}}}^{E_2}
\sigma_{\mathrm{X}}(E)E^{-\Gamma}dE
}
\label{eq:abundance_ratio}
\end{equation}
The abundance ratios $A_X/A_{\mathrm{Fe}}$, normalized to the corresponding solar ratios $(A_X/A_{\mathrm{Fe}})_{\odot}$, were  $3.0\pm0.7$, $1.2\pm0.2$, $0.9\pm0.1$, and $1.2\pm0.1$ for $X=\mathrm{Ar}$, Ca, Cr, and Ni, respectively; 
%
%The quoted uncertainties are 90\% statistical confidence intervals. 
the ratios for Ca, Cr, and Ni are consistent with the solar values, whereas that for Ar is enhanced by a factor of  three.
When comparing our results with those from previous studies, note that differences in the adopted solar abundances must be taken into account.
For example, the solar Ni/Fe abundance ratio of \citet{Lodders2009}, adopted in this study, differs appreciably from that of \citet{Anders1989} (\texttt{angr} in XSPEC), which was adopted by the previous study \citep{Nobukawa2010}.
Possible other systematic effects are discussed in Section~\ref{subsec:abundance_discussion}.

\section{Discussion}
\label{sec:Discussion}

\subsection{Kinematics of the Thermal Plasmas}
\label{subsec:plasma_dynamics}

We found that the low- and high-temperature plasma components show different line-of-sight kinematics. The best-fitting velocities are $v_{1}=-363\pm27~\mathrm{km~s^{-1}}$ and $v_{2}=156\pm87~\mathrm{km~s^{-1}}$, while the corresponding velocity broadenings are $\sigma_{1}=232\pm30~\mathrm{km~s^{-1}}$ and $\sigma_{2}=569\pm90~\mathrm{km~s^{-1}}$, for the low- and high-temperature plasmas, respectively. These differences suggest that the two plasma components may have distinct dynamical origins.

The velocity $v_{1}$ is constrained mainly by the He-like emission lines of S, Ar, and Ca below 5.4~keV. In this energy range, the systematic uncertainty of the Resolve energy scale is conservatively estimated to be  1~eV \citep{Eckart2025}, corresponding to velocity uncertainties of $\sim80$--$120$~$\mathrm{km~s^{-1}}$. Even allowing for this systematic uncertainty, the observed blueshift is substantially larger than the characteristic circular rotation velocities of  $\sim100$--$150$~$\mathrm{km~s^{-1}}$ within the central $\sim100$~pc of the Galaxy \citep{Sofue2013}, suggesting significant non-circular motion of the low-temperature plasma. 
Further investigation is needed to clarify the origin and dynamics of the low-temperature plasma.

\subsection{Comparison with Radio Molecular-Gas Observations}
\label{subsec:gas_structure}

The Doppler velocities measured from the neutral Fe and Ni lines are consistent within their uncertainties; their velocities in the Solar-system barycentric frame are $v_{\rm Fe}=27\pm6~\mathrm{km~s^{-1}}$ and $v_{\rm Ni}=51\pm27~\mathrm{km~s^{-1}}$. For comparison with radio molecular-line observations, we converted the velocity $v_{\rm Fe}$ to the local standard of rest (LSR) frame  \citep{Schoenrich2010}) and obtained $v_{Fe, \rm LSR}=37\pm6~\mathrm{km~s^{-1}}$.

Radio observations toward the XRISM fields show a prominent molecular-gas component at $v_{\rm LSR}\sim$20--70~$\mathrm{km~s^{-1}}$ \citep{Tsuboi1999}. 
The agreement between the Fe-line velocity and the radio observations provides direct kinematic evidence that the neutral Fe fluorescence detected with Resolve originates predominantly from the molecular gas traced by the radio observations, supporting the use of the fluorescent lines as probes of the elemental composition of the molecular cloud.

The Fe line also shows a velocity broadening of $\sigma_{\rm Fe}=52\pm14~\mathrm{km~s^{-1}}$, corresponding to an FWHM of approximately $120~\mathrm{km~s^{-1}}$. Since the spectrum analyzed here combines two adjacent XRISM fields, this width may include unresolved velocity differences among multiple molecular-gas components as well as the intrinsic velocity dispersion within individual clouds. A spatially resolved comparison between the X-ray fluorescence and radio molecular-line emission would provide further insight into the detailed structure of the molecular gas and is planned for future work.

\subsection{Elemental Abundance Pattern of the Molecular Gas}
\label{subsec:abundance_discussion}

Our measurements of the fluorescent lines yield the abundance ratios of Ar, Ca, Cr, and Ni relative to Fe in the cold molecular gas in the GC. The Ca/Fe, Cr/Fe, and Ni/Fe ratios are consistent with the corresponding solar ratios, whereas Ar/Fe$\sim 3$~solar is enhanced. This result provides the first direct determination of the abundance pattern of multiple heavy elements in GC molecular gas using X-ray fluorescence spectroscopy.

%For comparison, abundance ratios have been measured in several other astrophysical environments using X-ray spectroscopy. In the Circinus galaxy, XRISM measurements of cold reflecting material indicate subsolar Ar/Fe and Ca/Fe ratios and a supersolar Ni/Fe ratio \citep{XRISMCircinus2026}. The hot intracluster medium in the core of the Perseus Cluster shows abundance ratios close to the solar pattern for Ar/Fe, Ca/Fe, Cr/Fe, and Ni/Fe \citep{Simionescu2019}. Within the GC, \citet{Hua2023} measured the abundances of hot X-ray-emitting gas in the central parsec and found generally supersolar $\alpha$/Fe ratios. Direct quantitative comparison with these measurements should be made with caution because they probe different gas phases and use different abundance diagnostics. Nevertheless, the enhanced Ar/Fe ratio appears to be a distinctive feature of the molecular gas measured in the present study.

The derived abundance ratios may be affected by X-ray radiative transfer within the molecular cloud. Both the incident X-rays and the fluorescent photons are attenuated within the cloud, with the resulting reflection spectrum depending on the cloud geometry, column density, and viewing angle \citep{Walls2016}. Because this attenuation is energy dependent, the obtained Ar/Fe abundance ratio may be particularly affected: the Ar K edge and K$\alpha$ line lie at substantially lower energies than their Fe counterparts. In the present analysis, the net molecular-cloud self-absorption is represented phenomenologically by the Abs2 component. A more quantitative determination of the intrinsic Ar/Fe abundance ratio would require a self-consistent X-ray transfer calculation based on the three-dimensional geometry and density distribution of the cloud. Constraining these properties would require complementary radio observations of molecular lines.

Additional systematic uncertainties can arise from uncertainties in the adopted atomic data, including fluorescence yields and photoionization cross sections.
%The uncertainties quoted in Section~\ref{subsec:abundance_ratio} include only statistical uncertainties. 
Despite these limitations, the present measurements demonstrate that high-resolution X-ray fluorescence spectroscopy provides a direct means of investigating the heavy-element composition of cold molecular gas in the GC.

\subsection{Supernova Contributions and Chemical-Enrichment History}
\label{subsec:supernova_contribution}

We investigated what mixture of CCSNe and SNe~Ia can explain the observed abundance pattern. Following the framework of \citet{Mernier2016b}, we modeled the abundance ratios as a linear combination of CCSN yields from \citet{Nomoto2013} and SN~Ia yields from \citet{Seitenzahl2013}. 
We denote the fraction of CCSNe among the supernovae contributing to the enrichment by $f_{\rm CC}$; the corresponding SN~Ia fraction is $f_{\rm Ia}=1-f_{\rm CC}$.  For each trial value of $f_{\rm CC}$, the combined elemental yields were normalized to Fe, and the best-fitting $f_{\rm CC}$ was then determined by minimizing $\chi^{2}$ between the predicted and measured abundance ratios.

For the CCSN contribution, the yields were weighted by a Salpeter initial mass function (IMF), $dN/dM\propto M^{-2.35}$ \citep{Salpeter1955}, and integrated over progenitor masses of $13$--$40~M_{\odot}$. To estimate the dependence of $f_{\rm CC}$ on the assumed progenitor mass distribution, we also calculated it using a top-heavy IMF with a slope of $-0.45$ \citep{Bartko2010}.
The best-fitting $f_{\rm CC}$ changed by $\sim5$\% relative to that obtained with the Salpeter IMF.
For the progenitor initial metallicity, we adopted $Z=0.02$ in the baseline model, using the yields calculated by \citet{Nomoto2013}.
Infrared spectroscopy of GC stars indicates a broad metallicity distribution extending from subsolar to supersolar values (e.g., \cite{Thorsbro2020}). The appropriate progenitor metallicity for the enrichment of the GC molecular gas is therefore not uniquely determined. 
We examined yields for different initial metallicities and incorporated their dispersion as the uncertainty in the abundance pattern expected from CCSNe.

For the SN~Ia contribution, we adopted the N100 delayed-detonation model of \citet{Seitenzahl2013} as the baseline. Models with different numbers of ignition points produce different nucleosynthetic yields. Because the dominant ignition configuration among SNe~Ia in the GC is unknown, we incorporated the dispersion in the yields among these models as the uncertainty in the abundance pattern expected from SNe~Ia.

\begin{figure}
\begin{center}
\includegraphics[width=\columnwidth]{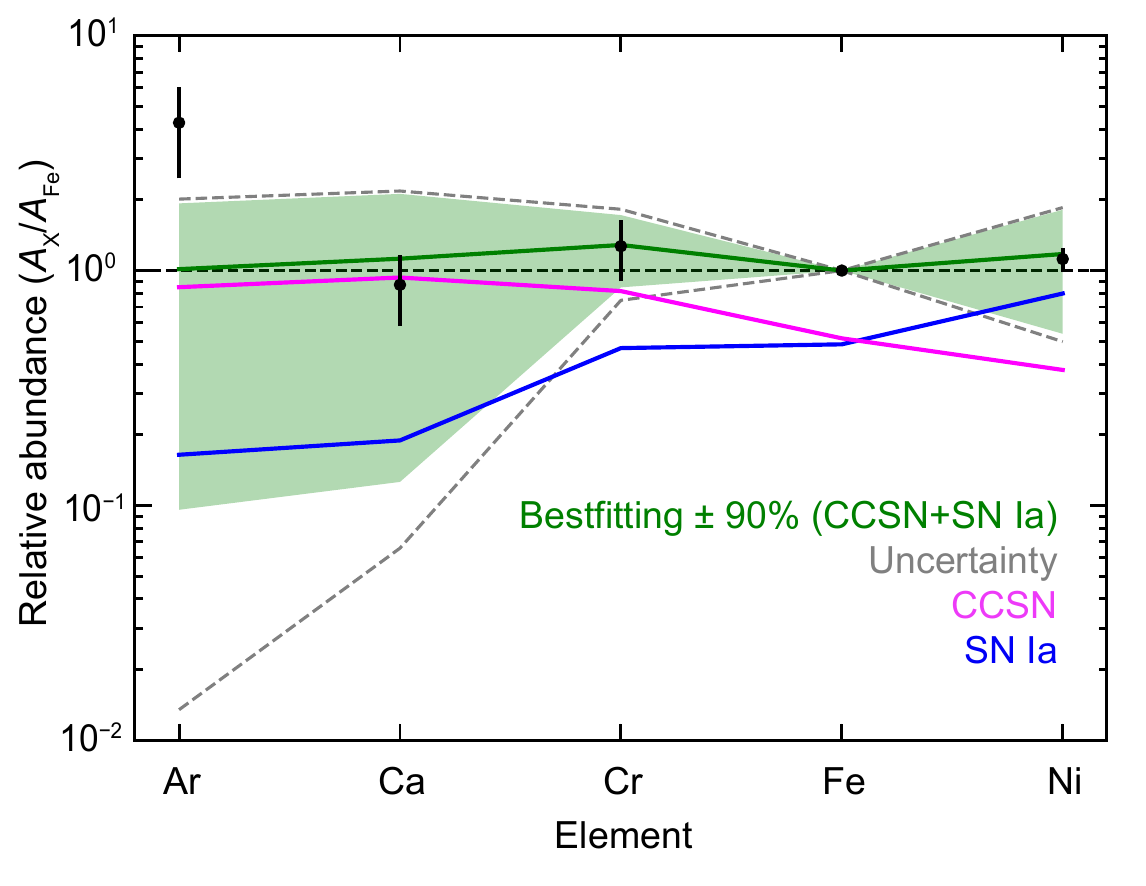}
\end{center}
\caption{
Elemental abundance ratios relative to Fe derived from the neutral lines. The measured ratios are compared with the best-fitting linear combination (green line) of the baseline CCSN (magenta line) and SN~Ia (blue line) yield models. The error bars on the data points indicate the 90\% confidence intervals, and the green hatched region indicates the 90\% confidence interval of the best-fitting abundance pattern. The gray dashed lines indicate the model uncertainty, estimated from the standard deviation of the best-fitting abundance patterns obtained using different combinations of SN~Ia and CCSN yield models (see text).
\\
{Alt text: Plot with Ar, Ca, Cr, Fe, and Ni along the horizontal axis. The vertical axis shows elemental abundance ratios relative to Fe on a logarithmic scale from 0.01 to 10.}
}
\label{fig:abundance}
\end{figure}

Figure~\ref{fig:abundance} compares the measured abundance ratios with those predicted by the best-fitting mixture of the CCSN and SN~Ia yield models. For the baseline mixture, the best-fitting CCSN fraction is $f_{\rm CC}=0.88$, indicating a strong CCSN contribution. The 90\% confidence lower limit is $f_{\rm CC}=0.37$, however, so a substantial SN~Ia contribution is also allowed.

The relatively large CCSN contribution is qualitatively consistent with ongoing massive star formation in the GC. However, the present-day abundance pattern of the molecular gas reflects the cumulative effects of nucleosynthesis, gas mixing, inflow, and outflow over long timescales and therefore cannot be directly translated into an instantaneous supernova rate. More precise measurements of the elemental abundance pattern, together with improved models of X-ray radiative transfer in molecular clouds and supernova yields, will provide tighter constraints on the past star-formation and chemical-enrichment history of the GC.

\section{Conclusion}
\label{sec:conclusion}

We analyzed data from three XRISM/Resolve observations to investigate the elemental composition of molecular gas in the Galactic Center (GC). The high spectral resolution of Resolve enabled us to separate weak neutral K-shell fluorescent lines from nearby emission features produced by highly ionized thermal plasmas. In addition to the prominent neutral Fe K-shell lines, we detected neutral K-shell emission from Ar, Ca, Cr, and Ni and obtained an upper limit on the surface brightness of the Mn K$\alpha$ line.

The Doppler velocity of the neutral Fe emission was measured to be $27\pm6~{\rm km~s^{-1}}$ in the Solar-system barycentric frame, corresponding to $v_{\rm LSR}=37\pm6~{\rm km~s^{-1}}$. This velocity is consistent with that of the molecular gas observed at radio wavelengths, providing kinematic support for the association of the neutral fluorescent emission with the GC molecular cloud.

We derived the elemental abundance ratios relative to Fe from the measured fluorescent-line intensities. The Ca/Fe, Cr/Fe, and Ni/Fe ratios are consistent with the corresponding solar ratios, whereas Ar/Fe is enhanced to  $3.0\pm0.7$ times the solar ratio. We then compared the measured abundance pattern with combinations of core-collapse supernova (CCSN) and Type~Ia supernova (SN~Ia) nucleosynthetic yield models. Using the CCSN yields of \citet{Nomoto2013} with $Z=0.02$, a Salpeter initial mass function, and the N100 SN~Ia model of \citet{Seitenzahl2013}, we obtained a best-fitting CCSN fraction of 88\% with the 90\% confidence lower limit of 37\%. The measured abundance pattern favors a substantial CCSN contribution to the chemical enrichment of the molecular gas, while a significant SN~Ia contribution remains allowed within the framework of the adopted yield models.

These results demonstrate that high-resolution X-ray fluorescence spectroscopy with XRISM/Resolve provides a new means of directly probing the chemical composition of cold molecular gas in the GC. Future observations of additional molecular clouds, together with improved treatment of X-ray radiative transfer within the clouds, will enable tighter constraints on the spatial variation of elemental abundances and on the past star-formation and supernova-enrichment history of the GC.

\begin{ack}
This work made use of data obtained with the XRISM mission. We thank the XRISM operations, calibration, and software teams for their efforts in planning, operating, and calibrating the mission. 
We are grateful to the members of the XRISM Galactic Center target team for useful discussions and comments on the analysis.
\end{ack}

%\section*{Acknowledgments}
%We thank the XRISM operations, calibration, and software teams for their efforts in planning, operating, and calibrating the mission. This work made use of data obtained with the XRISM mission. We are grateful to the members of the XRISM Galactic Center team for useful discussions and comments on the analysis.
%

\section*{Funding}
% YA was supported by JST SPRING, Grant Number JPMJSP2182. 
% AY was supported by JST SPRING, Grant Number JPMJSP2115. 
This work was supported by JST SPRING, Grant Numbers JPMJSP2115 (AY) and JPMJSP2182 (YA). 
This work was also supported by JSPS KAKENHI Grant Numbers JP23H00128 (HM), JP23H00151 (KKN), JP23K22548 (YM), JP24K00677 (MN, SY, KKN, HU), and JP24K17105 (YK) as well as by the Sumitomo Foundation (KKN) and NASA grant 80NSSC23K0738 (QDW).

%\bibitem[Yamauchi et al.(2018)]{Yamauchi2018}
%Yamauchi, S., Nobukawa, M., Koyama, K., and Yonemori, M.\ 2018,
%\pasj, 70, 82

%\bibitem[Henshaw et al.(2023)]{Henshaw2023}
%Henshaw, J. D., Barnes, A. T., Battersby, C., et al.\ 2023,
%in Protostars and Planets VII, ASP Conf.\ Ser., 534, 83

%\bibitem[Ryde et al.(2025a)]{Ryde2025}
%Ryde, N., Nandakumar, G., Schultheis, M., et al.\ 2025a,
%\apj, 979, 174

%\bibitem[Ryde et al.(2025b)]{RydeNSD2025}
%Ryde, N., Nandakumar, G., Albarracin, R., Schultheis, M.,
%Rojas-Arriagada, A., and Zoccali, M.\ 2025b,
%\aap, 699, A176

%\bibitem[Morris and Serabyn(1996)]{Morris1996}
%Morris, M., and Serabyn, E.\ 1996,
%\araa, 34, 645

%\bibitem[Arnaud(1996)]{Arnaud1996}
%Arnaud, K.~A.\ 1996,
%in ASP Conf.\ Ser., Vol.~101,
%Astronomical Data Analysis Software and Systems V,
%ed.\ G.~H.~Jacoby and J.~Barnes
%(San Francisco, CA: ASP), 17

%\bibitem[Bearden(1967)]{Bearden1967}
%Bearden, J.~A.\ 1967,
%Rev.\ Mod.\ Phys., 39, 78

% OK
%\bibitem[Revnivtsev et al.(2009)]{Revnivtsev2009}
%Revnivtsev, M., Sazonov, S., Churazov, E., et al.\ 2009,
%Nature, 458, 1142

%\bibitem[Uchiyama et al.(2013)]{Uchiyama2013}
%Uchiyama, H., Nobukawa, M., Tsuru, T.~G., and Koyama, K.\ 2013,
%\pasj, 65, 19

%\section*{Supplementary data}

\end{document}